\documentclass[11pt,a4paper]{article}
\usepackage[margin=27mm]{geometry}
\usepackage[T1]{fontenc}
\usepackage[utf8]{inputenc}
\usepackage{lmodern,microtype}
\usepackage{amsmath,amssymb,amsthm,mathtools}
\usepackage{booktabs,array,tabularx}
\usepackage{setspace,enumitem}
\usepackage[round,authoryear]{natbib}
\usepackage{hyperref}
\hypersetup{colorlinks=true,allcolors=black,pdfauthor={Christian Jaag},
pdftitle={Financing Social Value: Private, Philanthropic, and State Capital}}
\setlist[itemize]{topsep=4pt,itemsep=2pt,leftmargin=1.5em}
\setlist[enumerate]{topsep=4pt,itemsep=2pt,leftmargin=1.6em}
\newtheorem{proposition}{Proposition}
\newtheorem{theorem}{Theorem}
\newtheorem{lemma}{Lemma}
\newcommand{\E}{\mathbb E}
\newcommand{\clip}[1]{\left[#1\right]_{[0,1]}}
\newcommand{\CP}{C_P}

\newcommand{\papertitle}{Financing Social Value: Private, Philanthropic, and State Capital}
\newcommand{\paperauthor}{Christian Jaag}
\newcommand{\paperaffiliations}{Somaha Foundation, Weinbergstrasse 102, 8006 Z\"urich, Switzerland; and Swiss Economics, Ottikerstrasse 7, 8006 Z\"urich, Switzerland}
\newcommand{\paperemail}{christian.jaag@somaha-stiftung.ch}
\newcommand{\paperdate}{27 November 2026}
\newcommand{\paperkeywords}{financing institutions; private capital; philanthropic capital; state capital; commitment; foundations}
\newcommand{\paperjel}{D64; G23; G32; H41; H43; L31}

\title{\textbf{\papertitle}}
\author{\paperauthor\thanks{\paperaffiliations. Email: \href{mailto:\paperemail}{\paperemail}.}}
\date{\paperdate}
\begin{document}
\maketitle
\begin{abstract}
\noindent
Which capital provider should finance a socially valuable project: a private investor, an endowed foundation, or government? We compare their financing authority when an implementing organization invests before later funds may be reallocated. Private and public providers choose costly protection; the foundation's existing purpose restricts eligible alternatives. The main result links private contract adjustment to the socially preferred provider. In an explicit binary payoff family, greater agreement between private and social rankings weakly increases welfare with protection held fixed and changes the distribution of private outside payoffs. We derive a nonempty parameter region in which the investor reduces protection, lowering investment and social welfare while increasing its financial surplus. The preferred provider may consequently switch to philanthropy or government, holding their characteristics fixed and maintaining strict nonstate participation. These are local comparisons near the withdrawal of full protection. Philanthropic costs value all displaced endowment uses, including continuation funds. The result extends to a class of smooth commitment costs. Public replication and contingent-contract benchmarks identify the institutional and contractual limits of the comparison.
\end{abstract}
\textbf{JEL classification:} \paperjel.

\section{Introduction}

A socially valuable project may attract several kinds of capital. A commercial investor values financial claims, an endowed foundation evaluates the contribution to its purpose, and government assesses social welfare. Initial access to funds therefore leaves a further question: which provider should retain authority over later financing? That authority matters when the implementing organization first develops skills, systems, or relationships whose value depends on continuation. The selected financier affects both the use of future resources and the investment made before new opportunities arrive.

This paper asks which of private, philanthropic, and state capital should finance the same socially valuable project. It holds the implementing activity fixed and compares three available financing institutions. Each supplies capital and controls subsequent disbursement. Private and public providers may purchase protection against future reallocation. A foundation enters with an existing purpose that excludes some alternatives and determines how it evaluates the remaining ones. Its formation and original endowment are taken as given. The comparison includes private and philanthropic participation, the social value of displaced uses of capital, and non-implementation.

The main contribution is an analytical result on the socially preferred capital provider when private contractual protection adjusts. In an explicit binary payoff family, greater agreement between private and social rankings weakly raises welfare with protection held fixed. The resulting change in private outside opportunities may also induce the investor to reduce protection. We derive a nonempty parameter region in which its financial surplus rises while its chosen protection, induced investment, and social welfare fall. These are local comparisons near the point at which the investor starts relaxing full protection. We then construct switches from private capital to either a foundation or government, holding their characteristics fixed and satisfying strict nonstate participation. The switches may occur with equal unit social opportunity costs of capital; the institutions retain their specified commitment technologies.

The result has a specific economic scope. The change in ranking agreement also changes the distribution of private alternative payoffs. An improvement in the dependence between private and social values that leaves private marginal payoffs fixed would leave the private contract and investment unchanged. The distinction identifies the adjustment responsible for the result. The comparison therefore evaluates the contract a financier chooses after its opportunity environment changes, together with the investment that contract induces.

The comparison concerns a funding decision among existing institutions. The foundation's endowment and charter are inherited, and using its assets displaces projects with current mission and social value. Its charter-based continuation rule may remain stable when the private financier changes its contractual protection. The value of that stability depends on the opportunities excluded, selection among eligible alternatives, and the full portfolio displaced. Private and public providers may purchase project-specific protection through the contracting and enforcement technologies available to them. The costs of these technologies are institutional primitives and remain fixed when the private payoff environment changes. Their political or legal origins are outside the model.

Government provides a welfare-maximizing benchmark with correct social selection and an explicit cost of binding later decisions. A replication result identifies the relevant institutional restriction: if government may implement or delegate every selected nonstate arrangement at weakly lower complete social cost, it weakly dominates those arrangements. The comparison therefore shows how limits on replication interact with endogenous private contracting.

Research infrastructure provides a concrete setting for these distinctions. UK Biobank's sequencing programme combined an initial publicly funded phase with a later phase financed by government, Wellcome, and pharmaceutical companies. Industry participants received a specified period of early data access \citep{ukb2023}. Its separate core-funding arrangements also contain successive awards and review conditions \citep[pp.~22, 60]{ukb2024}. These arrangements motivate the distinction between financial claims, mission benefits, continuation reviews, and project-specific implementation. Their shared governance also makes the limits of a single-provider comparison apparent.

\subsection{Relation to the literature}

The incentive cost of later intervention is well established. \citet{aghion1997} relate authority to initiative; \citet{gertner1994} compare control and redeployment in internal and external capital markets. Particularly close is \citet{brusco2005}: ex post efficient redistribution of corporate resources may reduce earlier managerial effort enough to lower value. \citet{rotemberg1994} show how restricting organizational scope may protect incentives. The present paper uses this investment--reallocation trade-off to study the choice of capital provider and the contract adjustment induced by a change in private opportunities.

The distinction also connects to commitment and delegation. \citet{cremer1995} explains how information may weaken credible commitments, while \citet{schmidt1996} connects ownership, information, and the credibility of subsidy withdrawal. \citet{dominguez2014} study a nonmonotone relationship between interest alignment and monitoring. These contributions motivate an explicit analysis of organizational adjustment. Here the commitment technology remains available, and the private financier changes its chosen use. The resulting comparison includes both its participation condition and a separate social evaluation of its contract.

Work on public and nonprofit organization explains why objectives and institutional restrictions influence investment. \citet{besley2001} study public-good ownership under incomplete contracts; \citet{glaeser2001nonprofit} analyze nonprofit status as a commitment to softer incentives. Mission matching also affects incentives \citep{besley2005competition}. Our unit of comparison is the financing institution of a fixed implementing organization. The foundation has an existing asset stock and purpose. The marginal cost of its participation is the value of the background projects actually displaced, consistent with the opportunity-cost logic of philanthropic allocation \citep{oehlsen2024prioritization}.

Recent models examine how public funding changes the behavior through which resources become services. \citet{hagen2024funding} show how grants alter strategic fundraising interactions between charities. \citet{bergh2026vouchers} studies how anticipated reductions in voucher payments weaken private innovation incentives. Here the implementing organization is held fixed, and the comparison concerns the institution controlling later disbursement. The central adjustment is a private financier's choice of protection against reallocation when its opportunity distribution changes.

Public earmarking supplies a further benchmark. \citet{brett2000political} and \citet{marsiliani2000time} analyze the commitment value and allocation cost of restricting future public discretion. Our public provider uses an available commitment technology and remains a welfare maximizer. The analysis keeps its institutional cost fixed when the private opportunity distribution changes. Thus the provider-switch result identifies an additional comparative-static force within a stated set of institutional opportunities; it does not derive a universal ranking of private, philanthropic, and public governance.

\section{Financing institutions and investment}\label{sec:model}

The comparison requires two steps for each institution: determine the investment induced by its continuation policy, then evaluate participation and social welfare using the same resource reference. We label private capital \(C\), philanthropic capital \(P\), and government capital \(G\). Throughout, \(\Pr\) denotes probability and \(\E\) expectation over the realized opportunity and any random protection of continuation.

\subsection{Projects, timing, and the financial commitment}

The focal project requires setup expenditure \(K>0\) and one subsequent financing tranche \(L>0\). The next tranche may support the focal project or an alternative. Setup is irreversible. Before the alternative arrives, the implementing organization chooses noncontractible project-specific investment \(i\geq0\), measured by the social value it adds if the focal project continues. Its resource cost is \(\nu i^2/2\), where \(\nu>0\) measures the curvature of investment cost. The organization values successful implementation through the benefit \(\rho i\), received only if the focal project continues; \(0<\rho<1\) is its exposure to the investment-created value. This exposure may represent intrinsic value attached to implementation. It is held fixed in the baseline; changing it through remuneration would require a different contract and cost calculation.

Let \(V(i)\) be the focal project's gross social value and \(Z\) the alternative's gross social value. These values include the implementer's intrinsic benefit as part of the investment-created social value. The focal project has baseline value \(\mu\), while \(\ell\) measures the alternative's distance above or below that baseline. A high-value alternative arrives with probability \(p\). We assume \(\mu>\ell>0\), \(0<L<\mu-\ell\), and \(0<p<1/2\), and specify
\begin{equation}
V(i)=\mu+i,\qquad
Z=\begin{cases}
\mu+\ell &\text{with probability }p,\\
\mu-\ell &\text{with probability }1-p,
\end{cases}
\label{eq:socialvalues}
\end{equation}
The probability restriction describes a setting in which an alternative superior to the unimproved focal project is relatively infrequent. The lower bound on \(\mu-\ell\) makes either alternative worth financing at cost \(L\). All values and expenditure are date-zero equivalents, and the values in \eqref{eq:socialvalues} are measured before paying that tranche. On entry, the continuation tranche is committed to this opportunity stream; later discretion concerns its recipient. The alternative and the focal project require the same \(L\); variable disbursement and release to background uses are considered in Section~\ref{sec:accountinglimit}.

The selected capital provider retains the residual decision over this later tranche. A private investor or government may choose \(x\in[0,1]\), the fraction of contingencies in which an enforceable commitment protects the focal project. The commitment is set before the state arrives and is independent of its realized values. It may be interpreted as the share of a large set of otherwise identical financing decisions that is protected. The cost is \(\gamma_kx^2/2\) for \(k\in\{C,G\}\), where \(\gamma_k>0\). These costs represent real contracting, enforcement, or institutional costs. They are primitives of the comparison, rather than a claim that one institution intrinsically has a cheaper technology.

The timing is: the provider is selected and setup is financed; any project-specific commitment is chosen; the implementer invests; the alternative arrives; and the selected institution applies its continuation rule. The implementer observes \(x\) when choosing investment; whether the realized decision is protected is resolved only afterwards. Investment and realized social value are unavailable as directly enforceable contract variables in the baseline. Section~\ref{sec:contracts} examines the additional instruments created by their verifiability.

\subsection{An explicit distribution of private opportunities}

The private investor values financial claims on the two projects. Denote the focal claim by \(R_F(i)=\theta(\mu+i)\), where \(0<\theta<1\) is the privately appropriable share of focal value; subscripts \(F\) and \(A\) identify the focal project and the alternative. The alternative's private payoff \(R_A\) is either a low value \(\underline r\) or a high value \(\bar r=\theta\mu+d\). Here \(d>0\) is the high alternative's private advantage over the unimproved focal project, and \(L\leq\underline r<\theta\mu\). The lower bound makes the outside continuation investment weakly preferable to retaining cash in either state.

To vary private selection in a fully specified way, let \(\alpha\in[0,1]\) parameterize the agreement of the private and social signals in the following joint distribution of \(R_A\) and \(Z\):
\begin{equation}
\begin{array}{c|cc}
 & R_A=\bar r & R_A=\underline r\\ \hline
Z=\mu+\ell & p\alpha & p(1-\alpha)\\
Z=\mu-\ell & (1-p)(1-\alpha)&(1-p)\alpha
\end{array},
\qquad \alpha\in[0,1].
\label{eq:joint}
\end{equation}
For \(i<\min\{\ell,d/\theta\}\), the private ranking agrees with the social ranking with probability \(\alpha\) in either social state. The distribution is specified for every investment, which also permits a check of deviations that cross either threshold.

It is useful to express all continuation rules through a common ranking parameter \(a\in[0,1]\). Let \(s=1-2p>0\) measure the probability imbalance between low and high social alternatives. Denote unprotected continuation by \(q_0(a)\), unprotected reallocation by \(r(a)\), and continuation with protection \(x\) by \(q(a,x)\). Their probabilities are
\begin{equation}
s=1-2p,\quad q_0(a)=p+sa,\quad r(a)=1-q_0(a),\quad
q(a,x)=q_0(a)+r(a)x.
\label{eq:q}
\end{equation}
Protection retains the focal project in an additional fraction \(x\) of the contingencies that would otherwise trigger reallocation, which explains the term \(r(a)x\). In the range where rankings remain unchanged, private finance uses \(a=\alpha\), whereas government uses \(a=1\) and therefore has \(q(1,x)=1-p+px\). For a generic accuracy \(a\), continuation in the low and high social-alternative states occurs with probabilities \(a+(1-a)x\) and \(1-a+ax\), respectively. These state-specific probabilities determine both investment incentives and allocation gains.

The same distribution also determines the investor's outside opportunities. Summing the high private-payoff column of \eqref{eq:joint} gives
\begin{equation}
\Pr(R_A=\bar r)=r(\alpha)=1-p-s\alpha.
\label{eq:marginal}
\end{equation}
Greater ranking agreement reduces the frequency of the high private outside payoff when \(p<1/2\). The theorem below concerns this explicitly specified joint-payoff change. With both marginal payoff distributions fixed, private optimization would face a different comparative-static experiment.

\subsection{Investment and its global validity}

Continuation matters before the allocation decision because it determines the payoff to specific investment. First hold the provider's ranking unchanged, so that the continuation probability \(q\) is constant on that investment branch. The unconstrained maximization of the branch's quadratic payoff gives the candidate
\begin{equation}
\max_{i\geq0}\left\{\rho qi-\frac{\nu i^2}{2}\right\},
\qquad
i=\delta q,\qquad \delta=\frac{\rho}{\nu}.
\label{eq:investment}
\end{equation}
The coefficient \(\delta=\rho/\nu\) is the investment the organization would choose under certain continuation; it measures the responsiveness of investment to its continuation probability. The candidate does not exceed \(\delta\). A complete argument must also check investments that change the provider's ranking. An investment above \(d/\theta\) defeats every private alternative, and one above \(\ell\) defeats every social alternative. The following condition ensures that such a jump is too costly to improve the implementer's payoff.

\begin{lemma}[Global investment choice]\label{lem:investment}
Suppose continuation has probability \(q\) below a threshold \(b\), and is at most certain at or above that threshold. If
\begin{equation}
b>\delta\left(1+\sqrt{1-q^2}\right),
\label{eq:global}
\end{equation}
then \(i=\delta q\) is the unique global optimum. For private and public financing, sufficient conditions valid for every \(x\in[0,1]\) are, respectively,
\begin{equation}
\frac d\theta>\delta\left(1+\sqrt{1-q_0(\alpha)^2}\right),
\qquad
\ell>\delta\left(1+\sqrt{p(2-p)}\right).
\label{eq:uniformglobal}
\end{equation}
\end{lemma}

Below the threshold, the optimal payoff is \(\rho^2q^2/(2\nu)\). At and above \(b>\delta\), even certain continuation yields at most \(\rho b-\nu b^2/2\). Inequality \eqref{eq:global} ranks the first payoff strictly above the second. Thus it verifies incentives for all investment choices and, under \eqref{eq:uniformglobal}, for every commitment the financier might choose. Appendix~\ref{app:proofs} gives the detailed proof.

We next use this investment response to evaluate the financing policy. Define \(\chi=\rho(2-\rho)/(2\nu)\), the net social investment contribution under certain continuation: substituting \(i=\delta\) into \(i-\nu i^2/2\) yields \(\chi\). Let \(B(a,x)\) denote a policy's incremental social contribution relative to financing the alternative, after investment cost and before setup and commitment costs. At the globally valid response \(i=\delta q(a,x)\), it equals
\begin{equation}
B(a,x)=\ell\left[x(1-2p)+(1-x)(a-p)\right]+\chi q(a,x)^2.
\label{eq:B}
\end{equation}
The first term measures the allocation gain or loss from retaining the focal project instead of the alternative. The second equals \(qi-\nu i^2/2\) and accounts for the value created by investment net of its resource cost. This decomposition lets us distinguish a better continuation policy from a merely higher willingness to finance.

As a benchmark, differentiate \(B\) with respect to ranking accuracy while holding protection fixed. Using the subscript \(a\) to denote this partial derivative gives
\begin{equation}
B_a(a,x)=(1-x)\left[\ell+2\chi s q(a,x)\right]>0
\quad\text{for }x<1.
\label{eq:Ba}
\end{equation}
The term \(\ell(1-x)\) is the allocation improvement. The remaining term is the higher net investment contribution when continuation becomes more likely. Both gains disappear at \(x=1\), where continuation is already certain. This fixed-protection benchmark will help isolate the private contract's adjustment in Section~\ref{sec:choice}.

\subsection{Participation and a common social reference}\label{sec:ledger}

The policy values in this subsection use the globally valid investment response established by Lemma~\ref{lem:investment}. An optimization over protection uses these expressions only when that response is valid for every protection level considered. Theorem~\ref{thm:main} establishes the required private validity in its parameter region; Theorem~\ref{thm:switch} adds the corresponding public condition.

The social reference is a feasible no-setup plan: government finances the alternative, at resource cost \(L\), and the background uses of all other funds continue. Its expected social value from the opportunity stream is \(\E Z-L\). Private and public resources have unit social opportunity cost. Private financing uses \(K+L\) and releases the reference public \(L\) for other uses. Public financing reassigns that existing \(L\) to the new opportunity stream and adds setup expenditure \(K\). Both arrangements therefore have net additional resource cost \(K\). This accounts for the later tranche in both plans.

Participation must be evaluated using the criterion of the institution supplying the funds. The private investor compares the proposed contract with its reservation opportunity, whose financial value is \(\E R_A-L\). Write \(R_{\mathrm{selected}}\) for the private payoff of the project receiving the continuation tranche. The contract yields \(\E R_{\mathrm{selected}}-(K+L)-\gamma_Cx^2/2\). Denote the difference by \(\Pi_C(\alpha,x)\), abbreviate \(q=q(\alpha,x)\), and define \(A=\theta\delta\), the coefficient of the investor's expected return from induced investment. Then
\begin{align}
\Pi_C(\alpha,x)
&=q\theta\mu+Aq^2-q_0(\alpha)\underline r-xr(\alpha)\bar r
-K-\frac{\gamma_C}{2}x^2 \notag\\
&=q_0(\alpha)(\theta\mu-\underline r)+Aq^2-xr(\alpha)d
-K-\frac{\gamma_C}{2}x^2,\qquad A=\theta\delta.
\label{eq:Pi}
\end{align}
The second line separates the baseline gain in low private-payoff states, the investment return \(Aq^2=q\theta i\), and the high private advantage \(d\) forgone in protected reallocation states. Setup and commitment costs complete the comparison. The investor chooses \(x_C^*\) to maximize \(\Pi_C\); its optimized financial surplus is \(\Pi_C^*=\Pi_C(\alpha,x_C^*)\), and participation requires \(\Pi_C^*\geq0\). A star denotes a chosen policy or its induced outcome. In particular, define \(q_C^*=q(\alpha,x_C^*)\) and \(i_C^*=\delta q_C^*\). The investor's financial reservation contract and the planner's public reference serve different decisions. The analysis is conditional on these opportunities; it does not model a market equilibrium among competing financial claims.

The social comparison evaluates each institution's actual policy. Let \(W_C\) be welfare under the private optimum, and let \(W_G^*\) be the maximum welfare obtained when government itself chooses protection \(x_G^*\). Adding setup and commitment costs to the common contribution \(B\) gives
\begin{equation}
W_C=B(\alpha,x_C^*)-K-\frac{\gamma_C}{2}(x_C^*)^2,
\qquad
W_G^*=\max_{x\in[0,1]}
\left\{B(1,x)-K-\frac{\gamma_G}{2}x^2\right\}.
\label{eq:WCG}
\end{equation}
Private finance maximizes \(\Pi_C\), whereas government maximizes the social expression in \eqref{eq:WCG}; this difference allows their chosen protection levels to differ. The public provider has no separate private participation constraint. Non-implementation is available at incremental value zero.

\subsection{A foundation with an existing purpose}\label{sec:foundation}

An endowed foundation supplies a third continuation rule because it evaluates impact under an existing fixed charter. Let \(x_P\in[0,1]\) be the probability that an alternative falls outside its purpose and therefore has zero mission value. Eligibility is independent of the social state. Conditional on eligibility, a parameter \(\beta\in[0,1]\) describes agreement between the mission and social signals. The exclusion probability and mission accuracy are fixed characteristics of the charter and opportunity distribution in the provider comparison.

Let \(M_F(i)=\eta(\mu+i)\) denote focal mission value, where \(0<\eta<1\) is the share of focal social value recognized by the charter. Eligible alternatives have high mission value \(m_H=\eta\mu+d_P\) or low mission value \(m_L\), with \(d_P>0\) and \(0\leq m_L<\eta\mu\). The parameter \(d_P\) is the high alternative's mission advantage over the unimproved focal project. The conditional joint distribution of the mission signal and social value is the analogue of \eqref{eq:joint}, with accuracy \(\beta\). Thus \(\beta\) is actual mission--social rank agreement on the investment range \(i<\min\{\ell,d_P/\eta\}\). The private signal, mission signal, and eligibility event may be drawn independently conditional on the social state; this gives one explicit joint construction. Mission and private payoffs may be restricted to lie below the corresponding social values. The existence construction in Appendix~\ref{app:existence} satisfies that additional restriction.

Let \(q_P=q(\beta,x_P)\) denote philanthropic continuation below the mission-ranking threshold. Excluded alternatives ensure continuation, while eligible alternatives are compared by mission value. To evaluate the resulting investment using the same global criterion as before, impose \(d_P/\eta>\delta(1+\sqrt{1-q_P^2})\). The foundation then induces investment \(i_P\) given by
\begin{equation}
q_P=q(\beta,x_P),\qquad i_P=\delta q_P.
\label{eq:qP}
\end{equation}
Lemma~\ref{lem:investment} applies with \(b=d_P/\eta\) and \(q=q_P\). Below this threshold the continuation probability is constant. An excluded alternative continues to have positive social value, even though the charter recognizes none of that value.

The foundation must also decide whether this opportunity justifies displacing uses of its endowment. The entire philanthropic disbursement \(F=K+L\) comes from its existing assets, whose uncommitted budget is \(E\geq F\). Index a continuum of background funding opportunities by \(\zeta\), with unit financing cost and enough project mass to absorb \(E\). An opportunity has social value \(v(\zeta)\geq0\) and mission value \(m_P(\zeta)\) satisfying \(0\leq m_P(\zeta)\leq v(\zeta)\). The foundation funds the highest mission-valued opportunities. With fixed tie-breaking, denote its nested funded portfolio at budget \(E\) by \(\mathcal A_P(E)\). The displaced portfolio, denoted \(\mathcal D_P(E,F)\), is
\begin{equation}
\mathcal D_P(E,F)=\mathcal A_P(E)\setminus\mathcal A_P(E-F).
\end{equation}
Because funding the new stream removes exactly these opportunities, the mission loss \(\Delta\Lambda_P(F)\) and social loss \(\Delta\Omega_P(F)\) must value this same project set:
\begin{equation}
\Delta\Lambda_P(F)=\int_{\mathcal D_P(E,F)}m_P(\zeta)\,d\zeta,
\qquad
\Delta\Omega_P(F)=\int_{\mathcal D_P(E,F)}v(\zeta)\,d\zeta.
\label{eq:portfolio}
\end{equation}
Integration sums values over the displaced project mass; with unit financing cost, that mass is \(F\). The pointwise bound on mission value gives \(0\leq\Delta\Lambda_P(F)\leq\Delta\Omega_P(F)\). Their difference measures the social benefits of displaced projects that the charter does not recognize. Both costs therefore follow from a common underlying portfolio.

In the social reference, the public \(L\) finances the alternative. If the foundation takes over, those public resources are released to uses worth \(L\). Let \(H_P(L)\in[0,L]\) be their mission-recognized value. It is zero when the released public resources serve other purposes. The foundation evaluates the mission gain caused by its participation relative to that public reference, including the projects displaced from its endowment. Denote this incremental mission value by \(\Phi_P\), its social welfare by \(W_P\), and its net additional social resource cost by \(\CP\). The complete comparison is
\begin{align}
\Phi_P
&=q_PM_F(i_P)-(1-x_P)q_0(\beta)m_L
-\Delta\Lambda_P(K+L)+H_P(L),\label{eq:PhiP}\\
W_P
&=B(\beta,x_P)-\CP,\qquad
\CP=\Delta\Omega_P(K+L)-L.
\label{eq:WP}
\end{align}
The mission expression subtracts the benefit of the alternative supplied in the public reference. High mission-alternative payoffs cancel because the foundation and the public reference supply the same alternative in eligible high-mission-signal states. The low mission value is forgone when the foundation retains the focal project instead. The remaining terms account for endowment displacement and the benefit of released public resources. The foundation participates if \(\Phi_P\geq0\). Its historical establishment cost is sunk; the losses in \eqref{eq:portfolio} are current opportunity costs. The separate value \(W_P\) shows whether a mission-justified grant also improves the social comparison.

For a transparent special case, suppose mission and social value per unit of displaced funding are constant over the relevant withdrawal range. Denote these values by \(\lambda_P\) and \(\omega_P\), respectively, so that \(\Delta\Lambda_P(F)=\lambda_PF\) and \(\Delta\Omega_P(F)=\omega_PF\). The common-portfolio construction implies \(0\leq\lambda_P\leq\omega_P\). Substitution into the social resource cost gives
\begin{equation}
\CP=\omega_PK+(\omega_P-1)L.
\label{eq:fullcost}
\end{equation}
Equation~\eqref{eq:fullcost} includes the opportunity cost of continuation funds. When \(\omega_P=1\), the common later resource cost cancels and \(\CP=K\). A higher social value of displaced endowment uses leaves an additional cost on both funding tranches. The treatment of released public resources depends on their destination: uses fully recognized by the charter have \(H_P(L)=L\), while uses outside its purpose have \(H_P(L)=0\).

\section{Choosing the capital provider}\label{sec:choice}

The comparison first checks whether each institution is willing to finance the project and then evaluates the welfare generated by its financing rule. Let \(\mathcal K\subseteq\{C,P,G\}\) contain government and each nonstate provider whose participation condition is satisfied. For a common notation in this choice problem, write \(W_G=W_G^*\). Let \(k=0\) denote the no-setup option and assign it incremental welfare \(W_0=0\). A socially preferred provider or no-setup choice, denoted by \(k^*\), satisfies
\begin{equation}
k^*\in\arg\max_{k\in\{0\}\cup\mathcal K} W_k.
\label{eq:assignment}
\end{equation}
The no-setup option retains the publicly financed alternative in Section~\ref{sec:ledger}. Equation~\eqref{eq:assignment} therefore compares actual financing policies with that feasible reference.

\subsection{A replication benchmark}

Before comparing institutions, it is useful to establish when their different labels have no independent welfare significance. If government can reproduce the outcomes and incentives of another financing arrangement, a nonstate advantage must come from a difference in complete costs or feasible arrangements. The following benchmark makes that requirement explicit.

\begin{proposition}[Replication and the public benchmark]\label{prop:replication}
Suppose government may implement or delegate each selected nonstate arrangement with the same continuation decisions, implementer incentives, and gross outcomes at weakly lower complete social cost. Its optimized welfare is then at least as large as welfare under each such arrangement.

In the binary baseline, with the common implementer exposure and valid global investment responses,
\begin{equation}
\gamma_G\leq\gamma_C\quad\Longrightarrow\quad W_G^*\geq W_C.
\label{eq:publicdominance}
\end{equation}
\end{proposition}

The first statement follows from inclusion of feasible arrangements. For the second, government may choose \(x_C^*\), faces no higher commitment cost, and has \(B(1,x_C^*)\geq B(\alpha,x_C^*)\) by \eqref{eq:Ba}. A private advantage therefore requires a restriction on replication. In this baseline it requires cheaper private commitment. The propositions below keep that institutional difference fixed and identify how the preferred provider changes when the private payoff environment improves its ranking agreement.

The foundation's existing charter is evaluated on the same conditional basis. Its historical establishment is already complete. Its value today reflects current investment, reallocation, and portfolio displacement. An advantage of using that charter need not imply that creating it would be socially desirable, or that a publicly financed arrangement with the same governance would be inferior.

\subsection{The private contract}

To determine which commitment enters the social comparison, first solve the investor's own problem. An increase in protection preserves more of the implementer's investment return but also displaces profitable alternatives and incurs a contracting cost. Differentiating the financial value in \eqref{eq:Pi}, with subscripts \(x\) and \(xx\) denoting its first and second partial derivatives with respect to protection, gives
\begin{equation}
\Pi_{C,x}=r(\alpha)\{2Aq(\alpha,x)-d\}-\gamma_Cx,
\qquad
\Pi_{C,xx}=2Ar(\alpha)^2-\gamma_C.
\label{eq:FOCprivate}
\end{equation}
When \(\gamma_C>2Ar(\alpha)^2\), contracting costs make this objective strictly concave. Define \([y]_{[0,1]}=\min\{1,\max\{0,y\}\}\), the projection of a real number \(y\) onto the feasible protection interval. The unique optimum is
\begin{equation}
x_C^*(\alpha)=
\clip{\frac{r(\alpha)\{2Aq_0(\alpha)-d\}}
{\gamma_C-2Ar(\alpha)^2}}.
\label{eq:xprivate}
\end{equation}
Protection changes continuation when the private alternative has the high payoff, which explains the factor \(r(\alpha)\) in \eqref{eq:FOCprivate}. The term \(2Aq\) combines the return from preserving investment with the additional investment induced by protection; \(d\) is the high alternative's premium over the focal project's baseline private payoff. Marginal contracting cost is \(\gamma_Cx\). The induced continuation and investment are the previously defined \(q_C^*(\alpha)\) and \(i_C^*(\alpha)=\delta q_C^*(\alpha)\).

The main result examines the point where the investor first relaxes full protection. At \(x=q=1\), the marginal financial gain before contracting costs is \(r(\alpha)(2A-d)\). For \(d<2A\), define \(D\) as its positive benefit term, \(t\) as the unprotected diversion probability at which that gain exactly covers marginal contracting cost, and \(\alpha_0\) as the corresponding ranking agreement:
\begin{equation}
D=2A-d,\qquad t=\frac{\gamma_C}{D},\qquad
\alpha_0=\frac{1-p-t}{s}.
\label{eq:transition}
\end{equation}
Thus \(r(\alpha_0)=t\) locates the transition. To determine whether the investor withdraws protection before society would prefer it to do so, let \(\mathcal S\) denote the social marginal value of protection at this point:
\begin{equation}
\mathcal S=\ell(1-p-\alpha_0)+2\chi t-\gamma_C.
\label{eq:socialmargin}
\end{equation}
Its three terms are the allocation effect of additional protection, its investment benefit, and its real contracting cost. Finally, let \(\Pi_0=\Pi_C(\alpha_0,1)\) denote the financial surplus at the transition. The next theorem gives sufficient conditions for private withdrawal to reduce welfare while preserving the investor's willingness to participate.

\begin{theorem}[Ranking agreement and endogenous protection]\label{thm:main}
Suppose
\begin{align}
&A<d<2A,\qquad p<t<\frac{D}{2A},\label{eq:cond1}\\
&\frac dA>1+\sqrt{t(2-t)},\qquad \ell>\delta,\qquad \mathcal S>0,
\label{eq:cond2}\\
&\Pi_0=(1-t)(\theta\mu-\underline r)+A-td-K-\frac{\gamma_C}{2}>0.
\label{eq:cond3}
\end{align}
There is a nonempty interval immediately above \(\alpha_0\) on which the unique private commitment is interior and
\begin{equation}
\frac{dx_C^*}{d\alpha}<0,\qquad
\frac{di_C^*}{d\alpha}<0,\qquad
\frac{dW_C}{d\alpha}<0,\qquad
\frac{d\Pi_C^*}{d\alpha}>0.
\label{eq:four}
\end{equation}
Private participation remains strict, and the implementer's investment response is globally optimal for every private commitment choice. Immediately below the transition, the private optimum is full commitment and private social welfare is constant in \(\alpha\).
\end{theorem}

The conditions are open and have a nonempty intersection; Appendix~\ref{app:existence} gives an exact witness. The bounds on \(d\) and \(t\) locate a transition with strict concavity. The first inequality in \eqref{eq:cond2} excludes investments that would overturn the private ranking, while \(\ell>\delta\) keeps induced investment below the social-ranking threshold. The condition \(\mathcal S>0\) has direct economic content: society still values an additional unit of protection when the investor starts withdrawing it. Strict \(\Pi_0>0\) ensures that the contract remains financially feasible throughout this local welfare comparison.

At full commitment no allocation decision is left open. The fixed-contract welfare effect \(B_a\), including the implementer's investment response, is therefore zero. Immediately above the transition, the investor reduces protection. To compare the two responses, evaluate derivatives at \(\alpha_0+\), the limit approached from above:
\begin{equation}
\left.\frac{dx_C^*}{d\alpha}\right|_{\alpha_0+}
=-\frac{sD}{t(D-2At)},\qquad
\left.\frac{dq_C^*}{d\alpha}\right|_{\alpha_0+}
=-\frac{sD}{D-2At}.
\label{eq:transitionderivatives}
\end{equation}
The reduction in contractual protection exceeds the improvement in unprotected continuation. Investment falls, and \(\mathcal S>0\) makes the total social effect negative. To assess the adjusted contract's financial attractiveness, apply the envelope theorem to the investor's optimized financial value:
\begin{equation}
\frac{d\Pi_C^*}{d\alpha}
=s\left[\theta\mu-\underline r+x_C^*d
+2Aq_C^*(1-x_C^*)\right]>0.
\label{eq:participationderivative}
\end{equation}
Because setup cost enters \(\Pi_C\) additively, the maximum privately financeable setup cost increases. Easier access to private capital and the welfare generated by its chosen financing arrangement move in opposite directions.

\subsection{A change in the preferred institution}

The private welfare decline changes provider choice when a participating public or philanthropic arrangement lies between two private welfare levels. To construct such comparisons, let \(G_0\) be welfare under flexible public financing, \(n\) its initial marginal gain from protection, and \(z\) the private welfare advantage over that public benchmark at the transition. Their expressions are
\begin{align}
G_0&=\ell(1-p)+\chi(1-p)^2-K,\label{eq:G0}\\
n&=p\{2\chi(1-p)-\ell\},\label{eq:n}\\
z&=W_C(\alpha_0)-G_0
=p\{(2-p)\chi-\ell\}-\frac{\gamma_C}{2}.
\label{eq:z}
\end{align}
In \(n\), the investment benefit \(2\chi p(1-p)\) is offset by the allocation loss \(p\ell\) from protecting the project when the alternative is better. The conditions below make flexible public financing worthwhile and place the private transition welfare within an interval that public commitment can attain. This allows a private welfare decline to change the preferred capital provider while the other institutions remain fixed.

\begin{theorem}[Changes in the socially preferred capital provider]\label{thm:switch}
In addition to Theorem~\ref{thm:main}, suppose
\begin{equation}
\ell>\delta\left(1+\sqrt{p(2-p)}\right),\qquad
G_0>0,\qquad n>0,\qquad 0<z<n/2.
\label{eq:switchconditions}
\end{equation}
Then there are two ranking-agreement levels \(\alpha_0<\alpha_1<\alpha_2\) with strict private participation and open sets of the remaining institutional parameters for each of the following outcomes:
\begin{enumerate}[label=(\roman*)]
\item Private capital is socially preferred at \(\alpha_1\), and government is preferred at \(\alpha_2\). A foundation is feasible throughout.
\item Private capital is socially preferred at \(\alpha_1\), and a foundation is preferred at \(\alpha_2\). Government is feasible throughout.
\end{enumerate}
Within each comparison, the public technology, foundation charter, and philanthropic opportunity costs stay fixed as \(\alpha\) changes. Both changes can be obtained with equal unit social opportunity costs of capital and strict nonstate participation. The parameter region has a nonempty subset in which private and mission payoffs are bounded by social value and the philanthropic mission opportunity cost also equals one.
\end{theorem}

To identify which public technologies produce the switch, solve the government's commitment problem and compare its optimized value with \(W_C\). When \(\gamma_G>2\chi p^2+n\), public commitment is interior and
\begin{equation}
x_G^*=\frac{n}{\gamma_G-2\chi p^2},\qquad
W_G^*=G_0+\frac{n^2}{2(\gamma_G-2\chi p^2)}.
\label{eq:publicsolution}
\end{equation}
The second expression separates flexible public welfare from the gain achieved by optimally adding protection. As \(\gamma_G\) increases over the stated range, that gain decreases from \(n/2\) towards zero. For \(G_0<W_C<G_0+n/2\), let \(\gamma_G^{\,CG}(\alpha)\) denote the public commitment-cost parameter at which private and public welfare coincide; the superscript \(CG\) identifies this pair of providers. Inverting the public value gives
\begin{equation}
\gamma_G^{\,CG}(\alpha)
=2\chi p^2+\frac{n^2}{2[W_C(\alpha)-G_0]}.
\label{eq:publicboundary}
\end{equation}
Public financing is preferred to private financing below this cost boundary, subject to comparison with the foundation and the no-setup option. To see how the boundary moves, differentiate with respect to \(\alpha\). Writing \(W_C'(\alpha)=dW_C(\alpha)/d\alpha\), on the falling segment of private welfare,
\begin{equation}
\frac{d\gamma_G^{\,CG}}{d\alpha}
=-\frac{n^2W_C'(\alpha)}
{2[W_C(\alpha)-G_0]^2}>0.
\label{eq:boundaryslope}
\end{equation}
Thus greater agreement between private and social rankings locally expands the public region in the \((\alpha,\gamma_G)\) comparison. The private contract's response reverses the positive welfare effect obtained when that contract is held fixed.

The corresponding philanthropic comparison asks how much net portfolio displacement society will accept in return for a fixed, participating foundation's continuation rule. Denote the private--philanthropic break-even cost by \(\CP^{\,CP}(\alpha)\), where the superscript \(CP\) identifies the compared providers. Equating \(W_P=B(\beta,x_P)-\CP\) with \(W_C\) gives
\begin{equation}
\CP^{\,CP}(\alpha)=B(\beta,x_P)-W_C(\alpha).
\label{eq:foundationboundary}
\end{equation}
Philanthropy is preferred to private finance when
\(\CP<\CP^{\,CP}(\alpha)\), conditional on participation and comparison with government. The right side increases on the falling segment of \(W_C\). The amount of portfolio displacement that philanthropy may justify therefore rises there. Actual changes in the background portfolio must respect the joint mission and social valuation in \eqref{eq:portfolio}.

The foundation-switch construction is feasible with the same unit social opportunity cost of resources as private and public financing. With \(\Delta\Omega_P(K+L)=K+L\), its net additional social cost is \(K\). Accurate mission selection and a fixed charter-based protection level then allow its welfare to lie between the two private welfare levels. On a nonempty subset of the parameter region, strict participation is also compatible with \(\Delta\Lambda_P(K+L)=K+L\) and a limited mission with \(H_P(L)=0\). The displaced foundation portfolio may be fully mission-aligned while released public funds serve other purposes. Appendix~\ref{app:existence} establishes this stronger existence claim without imposing it on every project configuration.

\subsection{Scope of the comparison}

Theorems~\ref{thm:main} and \ref{thm:switch} establish a local force in provider choice. Outside the identified region, the welfare gain at a fixed contract may dominate the effect of changing protection. The result supplies no general prescription to select an inaccurate financier. It requires evaluating selection and the financing commitment jointly.

An existing purpose-bound institution may likewise supply too much protection, select eligible alternatives poorly, or displace especially valuable background uses. Equations \eqref{eq:WP} and \eqref{eq:assignment} retain those costs. A sufficiently large setup requirement may make every feasible focal-project arrangement inferior to the no-setup reference. The distinction between financing willingness and socially preferred provision therefore remains central for all three institutions.

\section{Contractual robustness and institutional limits}\label{sec:contracts}

\subsection{Smooth commitment costs}

The quadratic specification makes the private choice explicit. To determine whether the result relies on that specification, consider a general cost of protection. Its slope at full commitment locates the withdrawal point, while its curvature determines whether the investor has a unique optimal response.

\begin{proposition}[Smooth private commitment costs]\label{prop:smooth}
Replace \(\gamma_Cx^2/2\) by an increasing cost \(g_C(x)\) that is twice continuously differentiable, denoted \(C^2\), with \(g_C(0)=0\). Its first and second derivatives are \(g_C'\) and \(g_C''\). In this extension, define the critical unprotected diversion probability \(t\) and transition accuracy \(\alpha_0\) by
\[
t=\frac{g_C'(1)}{2A-d},\qquad
\alpha_0=\frac{1-p-t}{s}.
\]
Assume the bounds on \(d,t\) and the global investment conditions of Theorem~\ref{thm:main}; assume \(g_C''(x)>2Ar(\alpha)^2\) for every \(x\in[0,1]\) and \(\alpha\) near \(\alpha_0\). Evaluate financial participation with \(g_C(1)\) replacing \(\gamma_C/2\) at the transition. Let \(\mathcal S_g\) be the social marginal value of protection there. If participation is strict and
\begin{equation}
\mathcal S_g=\ell(1-p-\alpha_0)+2\chi t-g_C'(1)>0,
\label{eq:smoothmargin}
\end{equation}
then the four strict signs in \eqref{eq:four} hold immediately above \(\alpha_0\).
\end{proposition}

The curvature assumption makes contracting costs dominate the convex financial return to induced investment, so that the investor's optimum remains unique. To determine the direction of its response, implicitly differentiate the private first-order condition
\(r(\alpha)\{2Aq(\alpha,x)-d\}-g_C'(x)=0\). At the transition,
\[
\left.\frac{dx_C^*}{d\alpha}\right|_{\alpha_0+}
=-\frac{s(2A-d)}{g_C''(1)-2At^2}<0.
\]
The direct welfare effect is again zero, while the remaining social effect is this derivative multiplied by \(\mathcal S_g\). The private participation derivative at the transition is \(s(\bar r-\underline r)>0\). The provider-switch proof extends by measuring the initial private welfare advantage with the full-protection cost \(g_C(1)\):
\(z=p\{(2-p)\chi-\ell\}-g_C(1)\).
The result therefore applies to this wider class of costs whenever the investor withdraws protection while its social marginal value remains positive.

\subsection{Observable states and selective continuation}

An additional contract may preserve a given investment incentive while improving the states in which funding continues. To measure the potential allocation gain, let \(u_L,u_H\in[0,1]\) denote continuation probabilities in the low and high social-alternative states. Their weighted average \(q\) determines the investment incentive. On a branch with globally valid investment responses,
\begin{equation}
q=(1-p)u_L+pu_H,\qquad i=\delta q.
\end{equation}
The social gain over financing the alternative, net of investment cost and before setup and contracting costs, is \(\ell[(1-p)u_L-pu_H]+\chi q^2\). Holding \(q\) fixed holds both investment and its cost fixed. This isolates what a more selective continuation rule can achieve through allocation alone.

\begin{lemma}[Efficient continuation at a given probability]\label{lem:frontier}
For any fixed \(q\), the best social allocation retains the focal project in low-alternative states first. Denote its social gain, net of investment cost and before setup and contracting costs, by \(\mathcal B(q)\). Then
\begin{equation}
\mathcal B(q)=
\begin{cases}
\ell q+\chi q^2,&q\leq1-p,\\
\ell[2(1-p)-q]+\chi q^2,&q\geq1-p.
\end{cases}
\label{eq:frontier}
\end{equation}
For the baseline private rule with \(q\geq1-p\), the gross gain from this allocation at the same investment incentive equals
\begin{equation}
2\ell(1-p)(1-\alpha)(1-x).
\label{eq:selectivegain}
\end{equation}
\end{lemma}

At fixed \(q\), minimizing continuation in the high-alternative state maximizes the allocation term. Up to \(q=1-p\), all required continuation can occur in low-alternative states. Beyond that point, some high-alternative states must also retain the focal project. The gain in \eqref{eq:selectivegain} values reallocating retention from a high-alternative state to a low-alternative state: each such shift gains \(2\ell\), while preserving investment. The public rule already achieves this frontier for \(q\geq1-p\), although its implementation cost remains relevant. A private contract conditioned on verifiable social states could reach the same allocation. Its availability, cost, and effect on the private objective must be specified before reoptimizing the contract. Theorems~\ref{thm:main} and \ref{thm:switch} concern the stated noncontingent protection technology and the smooth-cost extension; richer contract sets require their own optimization.

A further benchmark isolates the role of noncontractible investment. Suppose a social planner may enforce its chosen investment without additional contracting cost and may condition continuation on the state. Conditional on undertaking setup, its best incremental social value is
\begin{equation}
\max_{i\geq0}
\left\{\E\max\{\mu+i,Z\}-\E Z-\frac{\nu i^2}{2}-K\right\}.
\label{eq:firstbest}
\end{equation}
The expectation of the maximum selects the better social project after investment; the remaining terms subtract the reference alternative, real investment cost, and setup expenditure. The common continuation tranche cancels against the reference. Setup is strictly preferred when this maximized value is positive, and the full planning value is its maximum with zero. Because investment is directly enforceable in this benchmark, continuation can follow social value without sacrificing implementation incentives.

\subsection{Implementer incentives, foundation contracts, and delegation}

The common implementer exposure isolates the effect of continuation policy. To assess small differences in remuneration or motivation, let \(\rho_C,\rho_P,\rho_G\) denote the implementer's exposure under private, philanthropic, and public financing, respectively. Strict private participation, unique commitment choices, and strict welfare comparisons persist under sufficiently small changes around their common baseline value \(\rho\). The global inequalities in Lemma~\ref{lem:investment} provide a uniform margin against rank-changing investment deviations. Consequently, the provider reversals survive these small differences on the same strategy spaces. This is local robustness to incentive heterogeneity. Large differences may change the preferred institution.

An enforceable bonus that changes exposure to investment-created output would require its payment to enter the financier's objective and participation condition. Allowing \(\rho\) to be selected freely while retaining the original objectives would omit that cost. The relevant comparison would then jointly optimize remuneration and continuation. The existing result places a boundary on such a claim: enforceable investment without additional contracting costs leads to \eqref{eq:firstbest}.

A foundation may also add grant-level commitments to its pre-existing charter. If its feasible contracts, opportunity costs, and mission-valued payoffs are independent of \(\alpha\), its optimized comparison value remains constant in the private opportunity experiment, with fixed selection among any tied mission optima. The local decline of \(W_C-W_P\) then remains. A provider switch still requires that this optimized foundation value lie in the relevant welfare interval. We therefore avoid treating fixed charter protection as a universally optimal philanthropic contract.

The baseline combines the capital source with residual continuation authority. Public funding delegated to an independently governed foundation, or private financial claims combined with mission-based control, creates additional arrangements. Proposition~\ref{prop:replication} identifies their significance. A public arrangement that reproduces the nonstate continuation and incentive policy at weakly lower complete cost weakly dominates it. The paper's provider comparisons are conditional on the available institutional arrangements and their enforceability.

\subsection{Variable resource use and background opportunities}\label{sec:accountinglimit}

The resource calculation in \eqref{eq:fullcost} covers the entire common continuation tranche. If later funding amounts depend on the selected project, if resources may be returned to the background portfolio, or if co-financing changes who bears them, the fixed-\(L\) formulas need revision. A general ledger clarifies which terms must be recalculated.

For provider \(k\), let \(S_k\) be the realized gross social value of the selected project and \(S_{\mathrm{ref}}\) that of the reference project, equal to \(Z\) in the baseline. Let \(i_k\) denote induced investment and \(c(i_k)=\nu i_k^2/2\) its real cost. Write \(\Delta S_{\mathrm{background},k}\) for the expected net social loss from all displaced uses of financing resources, including setup and continuation, after crediting released resources. Finally, let \(C_{\mathrm{contract},k}\) be the expected real cost of contracting and enforcement. Then
\begin{equation}
W_k=\E[S_k-S_{\mathrm{ref}}]-c(i_k)
-\Delta S_{\mathrm{background},k}-C_{\mathrm{contract},k}.
\label{eq:generalledger}
\end{equation}
In the baseline, \(\Delta S_{\mathrm{background},k}=K\) for private and public financing and equals \(\CP\) for philanthropic financing. The corresponding contracting costs are \(\gamma_C(x_C^*)^2/2\), \(\gamma_G(x_G^*)^2/2\), and zero for the existing charter. These substitutions recover the earlier welfare expressions. For a foundation, the participation calculation values the same displaced projects and released resources through its mission. This accounting prevents resources from being omitted or charged twice.

When such additional costs are constant in \(\alpha\) and in the chosen private commitment, they shift provider boundaries without changing the private derivatives in Theorem~\ref{thm:main}. Costs that respond to commitment or the payoff distribution alter the optimization problem itself. This distinction also limits an interpretation of ranking agreement as a comprehensive measure of institutional quality.

\section{Application and observable implications}

A longitudinal research resource makes the stages of the model concrete. The implementing organization develops protocols, specialist teams, and data systems before the full value of future research is known. These investments may be valuable principally if the programme continues. An additional funding decision later competes with another research opportunity. Private returns, the mission of a charitable funder, and broad social gains may assign different values to that choice.

UK Biobank provides documented examples of several relevant features. Its genome-sequencing programme followed a publicly financed initial phase with a main programme supported by government, Wellcome, and four pharmaceutical companies. Industry funders obtained nine months of exclusive data access before wider release \citep{ukb2023}. This is a concrete private benefit associated with an activity whose research value extends beyond the funders. Separately, its 2024 financial statements describe a core award for July 2022--June 2024, a subsequent award after specified conditions were met, and a further review affecting funding beyond June 2027 \citep[pp.~22, 60]{ukb2024}. The sequencing arrangement and the core award are distinct funding arrangements.

These facts motivate staged finance and different valuations. They do not identify the model's ranking parameters or establish the counterfactual best funder. In particular, the observed consortium uses shared financing and governance. The single-provider model evaluates alternatives to a financing arrangement; it does not claim to reproduce that consortium's full contract. The interpretation of protocols and systems as project-specific investment is an analytical mapping.

Three empirical objects would make the mechanism assessable. First, ranking agreement requires paired evaluations of the focal project and its alternatives: expected private claims and an independently assessed measure of social contribution. Second, contractual protection concerns the extent to which a later funding decision is already fixed, rather than simply the observed length of the relationship. Third, investment should be measured before renewal outcomes and should be specific enough that continuation affects its payoff.

The distinctive prediction is conditional. In the region where an investor starts relaxing nearly complete protection, a change in the private opportunity environment associated with more accurate rankings should be accompanied by weaker protection and lower project-specific investment, even as the project becomes more financially attractive. The joint movement matters: higher private participation alone would not identify the mechanism. Public or philanthropic comparisons require the same project characteristics, full resource displacement, and information on their available commitment arrangements.

A fixed philanthropic purpose is potentially valuable when it preserves implementation incentives in precisely this region. Its relevance depends on mission selection and the forgone portfolio as well as persistence. The same observation cautions against selecting a capital source from its initial willingness to fund or its observed continuation rate alone.

\section{Conclusion}

The socially preferred source of capital depends on the financing policy it induces. A private investor, a purpose-bound foundation, and government may finance the same implementing organization while valuing later opportunities differently. Their choices affect specific investment as well as the eventual allocation of resources.

The paper establishes a conditional reversal in the relationship between private--social ranking agreement and preferred financing. Within a specified joint payoff family, better ranking agreement raises private participation but may lead the investor to purchase less protection. Investment and privately financed social welfare then fall. Analytical conditions generate changes from private to public or philanthropic financing while the other institutions remain fixed. The mechanism applies to a smooth class of commitment costs and has explicit limits under richer contract possibilities.

A replication benchmark and a complete philanthropic resource calculation discipline the institutional interpretation. Nonstate superiority requires a relevant difference in feasible arrangements or full social costs. Existing purpose restrictions have value conditional on their investment effects, their allocation consequences, and the projects displaced by all funds committed. These comparisons preserve the original distinction: a capital provider's willingness to finance a socially valuable project leaves open whether that provider should control its financing.

\section*{Acknowledgments}
\noindent\textit{Funding.} The author received funding only from the institutions with which he is affiliated. No other external funding was received.

\smallskip
\noindent\textit{Generative AI use.} The author used ChatGPT (OpenAI) for support in reviewing theoretical arguments, scrutinizing derivations, and editing the manuscript. The author is responsible for the content.

\section*{Declaration of competing interest}
The author declares that he has no known competing financial interests or personal relationships that could have appeared to influence the work reported in this paper.

\section*{Data availability}
This theoretical study does not collect or analyze an empirical dataset. The institutional illustration draws on cited public documents. The accompanying computational supplement contains the Python program and generated results used to check the analytical conditions and an existence witness. These checks support the proofs and do not constitute an empirical calibration.

\section*{Ethics statement}
This study involves no human participants, animals, or personal data. Ethics approval and informed consent are not applicable.
\begingroup
\small
\setstretch{1.05}
\urlstyle{same}

\endgroup

\clearpage
\appendix
\numberwithin{equation}{section}
\section{Proofs and constructions}\label{app:proofs}

\subsection{Payoff identities}\label{app:payoffs}

The payoff identities evaluate selection, investment, and resource displacement relative to the same reference. For accuracy \(a\) and protection \(x\), the low-state and high-state continuation probabilities are, respectively,
\[
u_L=a+(1-a)x,\qquad u_H=1-a+ax.
\]
Their weighted average is \(q=(1-p)u_L+pu_H=q(a,x)\). Relative to implementing the alternative, retention changes gross social value by \(i+\ell\) in the low state and by \(i-\ell\) in the high state. Hence the expected gain, net of investment cost, is
\begin{align}
&(1-p)u_L(i+\ell)+pu_H(i-\ell)-\frac{\nu i^2}{2}\notag\\
&\hspace{1em}=qi-\frac{\nu i^2}{2}
+\ell\{x(1-2p)+(1-x)(a-p)\}.
\label{app:eq:grossgain}
\end{align}
At \(i=\delta q\), the investment contribution \(qi-\nu i^2/2\) equals \(\chi q^2\), which proves \eqref{eq:B}. The remaining term values which alternatives are displaced. Differentiation at fixed \(x\) gives \eqref{eq:Ba}: better rankings improve this selection term and induce more investment through a higher continuation probability.

For private financing, abbreviate \(q=q(\alpha,x)\), \(q_0=q_0(\alpha)\), and \(r=r(\alpha)\). The focal project is retained whenever the alternative has the low private payoff and in the protected fraction of high-payoff contingencies. Thus expected selected private payoff is
\[
q\theta(\mu+i)+(1-x)r\bar r,
\]
whereas the reservation alternative yields \(q_0\underline r+r\bar r\). The common continuation expenditure \(L\) cancels between these financial plans. Substituting \(i=\delta q\) and subtracting setup and contracting costs gives \eqref{eq:Pi}.

The foundation's participation calculation must credit mission benefits already supplied by the public reference. Its expected mission value from that alternative is
\[
(1-x_P)\{q_0(\beta)m_L+r(\beta)m_H\}.
\]
Selected mission value under philanthropic financing is
\[
q_PM_F(i_P)+(1-x_P)r(\beta)m_H.
\]
Subtracting the reference cancels the high mission-payoff term and leaves the first two terms of \eqref{eq:PhiP}. The remaining terms value the displaced background portfolio and the released public resources. The full asset withdrawal is \(K+L\), so its social cost relative to the common reference is
\[
\Delta\Omega_P(K+L)-L.
\]
This yields \eqref{eq:WP} and, under the linear portfolio specification, \eqref{eq:fullcost}. In particular, \(\omega_P=1\) gives \(\CP=K\), while \(\lambda_P=1\) and \(H_P(L)=0\) leave the full \(K+L\) in the foundation's participation calculation. The cancellation of a social resource cost therefore need not imply a cancellation in the foundation's own participation calculation.

\subsection{Global investment choice}\label{app:global}

\begin{proof}[Proof of Lemma~\ref{lem:investment}]
A possible deviation raises investment enough to defeat the high-valued alternative. Its payoff under certain continuation is an upper bound for all actual continuation rules above the threshold.

For \(i<b\), the implementer's strictly concave objective is \(\rho qi-\nu i^2/2\). Its unconstrained maximizer is \(\delta q\), with value \(\rho^2q^2/(2\nu)\). Condition \eqref{eq:global} implies \(b>\delta\), so this candidate lies strictly below the threshold. For \(i\geq b\), continuation with probability at most one yields utility at most
\[
\max_{i\geq b}\left\{\rho i-\frac{\nu i^2}{2}\right\}
=\rho b-\frac{\nu b^2}{2}.
\]
The equality uses \(b>\delta\). Let \(y=b/\delta>1\) measure the threshold relative to investment under certain continuation. The bound is strictly smaller than the candidate's utility if and only if
\[
2y-y^2<q^2,
\]
equivalently \(y>1+\sqrt{1-q^2}\). The conclusion includes every tie-breaking rule at \(b\).

Under private financing the ranking changes at \(b=d/\theta\), and \(q(\alpha,x)\geq q_0(\alpha)\) for every \(x\). Under public financing it changes at \(b=\ell\), and \(q(1,x)\geq1-p\). Since the sufficient lower bound on \(b\) decreases with \(q\), applying the lemma to these minimum probabilities gives \eqref{eq:uniformglobal}.
\end{proof}

\subsection{The replication benchmark}\label{app:replication}

\begin{proof}[Proof of Proposition~\ref{prop:replication}]
Under the stated replication hypothesis, each selected nonstate arrangement belongs to the public feasible set with the same gross social outcomes and weakly lower complete cost. Maximizing over that set establishes the first claim.

For the binary comparison, let \(x_C^*\) be the private choice. Then
\begin{align}
W_G^*
&\geq B(1,x_C^*)-K-\frac{\gamma_G}{2}(x_C^*)^2\notag\\
&\geq B(\alpha,x_C^*)-K-\frac{\gamma_C}{2}(x_C^*)^2
=W_C.
\end{align}
The second inequality follows from \eqref{eq:Ba} and \(\gamma_G\leq\gamma_C\). Valid global investment responses ensure that all compared policies are evaluated at their implementers' actual choices.
\end{proof}

\subsection{The private commitment transition}\label{app:main}

\begin{proof}[Proof of Theorem~\ref{thm:main}]
The proof first locates the investor's departure from full protection and verifies the investment response underlying that choice. It then compares the resulting private and social changes. The bounds \(A<d<2A\) imply \(0<D<A\). Consequently,
\[
p<t<\frac{D}{2A}<\frac12<1-p,
\]
and \(\alpha_0\in(0,1)\). At the transition, \(r=t\), \(q_0=1-t\), and \(\gamma_C=tD\). The curvature margin is
\begin{equation}
\gamma_C-2At^2=t(D-2At)>0.
\label{app:eq:curvature}
\end{equation}
It remains positive for \(\alpha\) sufficiently close to \(\alpha_0\).

First verify that the objective being optimized uses global investment choices. Since \(A=\theta\delta\), the first inequality in \eqref{eq:cond2} is exactly the private condition in \eqref{eq:uniformglobal} at \(\alpha_0\). It holds strictly and therefore throughout a neighborhood. For \(\alpha\geq\alpha_0\), \(q_0(\alpha)\) increases, making that sufficient condition weaker. Lemma~\ref{lem:investment} thus verifies \(i=\delta q\) for every commitment considered by the investor. These investments are at most \(\delta<\ell\), so the social ranking in \eqref{eq:B} is also valid.

To locate the transition, write the unconstrained commitment choice as a function \(x(r)\) of the probability of a high private outside payoff. Strict concavity and \eqref{eq:FOCprivate} give
\begin{equation}
x(r)=\frac{r(D-2Ar)}{\gamma_C-2Ar^2}
=1+\frac{rD-\gamma_C}{\gamma_C-2Ar^2}.
\label{app:eq:xtransition}
\end{equation}
At \(r=t\), it equals one. Immediately to the right in \(\alpha\), \(r<t\), and the choice is strictly below one and above zero. Immediately to the left, the unconstrained choice exceeds one, so the unique constrained optimum is one. Differentiating \eqref{app:eq:xtransition} and using \(r'(\alpha)=-s\) gives
\[
x_C^{*\prime}(\alpha_0+)
=-\frac{sD}{t(D-2At)}<0.
\]
Since \(q_C^*=1-r(1-x_C^*)\),
\[
q_C^{*\prime}(\alpha_0+)=t x_C^{*\prime}(\alpha_0+)
=-\frac{sD}{D-2At}<0.
\]
The investment derivative is \(\delta q_C^{*\prime}\).

To distinguish the effect at a fixed contract from the investor's contract response, define pre-optimization social welfare by
\[
\widetilde W_C(\alpha,x)=B(\alpha,x)-K-\frac{\gamma_C}{2}x^2.
\]
Thus \(W_C(\alpha)=\widetilde W_C(\alpha,x_C^*(\alpha))\). Subscripts after the comma denote partial derivatives. They are
\begin{align}
\widetilde W_{C,\alpha}&=(1-x)\{\ell+2\chi s q\},\notag\\
\widetilde W_{C,x}&=\ell(1-p-\alpha)+2\chi rq-\gamma_Cx.
\label{app:eq:Wpartials}
\end{align}
At the transition \(x=q=1\), the first is zero and the second is \(\mathcal S\). Hence
\begin{equation}
W_C'(\alpha_0+)
=-\frac{sD\mathcal S}{t(D-2At)}<0.
\label{app:eq:Wright}
\end{equation}
Continuity of the interior solution and these derivatives yields a nonempty right interval with the first three signs in \eqref{eq:four}.

The envelope derivative of \eqref{eq:Pi} is
\[
\Pi_C^{*\prime}(\alpha)
=s\{\theta\mu-\underline r+x_C^*d
+2Aq_C^*(1-x_C^*)\}>0.
\]
The strict participation value at the transition is precisely \(\Pi_0\). Participation therefore remains strict on a sufficiently small interval. When \(x_C^*=1\), social welfare equals
\begin{equation}
W_C(\alpha_0)=\ell s+\chi-K-\frac{\gamma_C}{2},
\label{app:eq:Wtransition}
\end{equation}
independently of \(\alpha\), establishing the final assertion.
\end{proof}

\subsection{Changes in the preferred capital provider}\label{app:switch}

\begin{proof}[Proof of Theorem~\ref{thm:switch}]
\emph{Private and public welfare.}
To turn a decline in private welfare into a change of provider, a fixed competing institution must attain a value between two private welfare levels. We first determine the public values that its commitment technology may deliver. The additional investment condition in \eqref{eq:switchconditions} applies Lemma~\ref{lem:investment} to every public commitment choice. Denote public welfare before optimizing commitment by \(\widetilde W_G(x)=B(1,x)-K-\gamma_Gx^2/2\). Expanding this objective gives
\begin{equation}
\widetilde W_G(x)=G_0+nx-\frac{\gamma_G-2\chi p^2}{2}x^2.
\label{app:eq:publicquadratic}
\end{equation}
For \(\gamma_G>2\chi p^2+n\), the objective is strictly concave and its unique global optimum is interior. Solving its first-order condition gives \eqref{eq:publicsolution}. As \(\gamma_G\) ranges over this interval, optimized public welfare ranges continuously and strictly decreasingly over
\[
(G_0,G_0+n/2).
\]
By \(0<z<n/2\), the private transition welfare lies strictly inside this interval. Theorem~\ref{thm:main} permits a choice of \(\alpha_0<\alpha_1<\alpha_2\) sufficiently close to the transition such that
\begin{equation}
G_0<W_C(\alpha_2)<W_C(\alpha_1)<G_0+n/2.
\label{app:eq:privateinterval}
\end{equation}
Both private participation constraints are strict.

Let \(w\in(G_0,G_0+n/2)\) be a target public welfare level. The following inverse function, \(\Gamma(w)\), gives the public commitment-cost parameter that attains it:
\begin{equation}
\Gamma(w)=2\chi p^2+\frac{n^2}{2(w-G_0)}.
\label{app:eq:Gamma}
\end{equation}
Any public commitment cost in the nonempty open interval
\begin{equation}
\gamma_G\in
\bigl(\Gamma(W_C(\alpha_1)),\Gamma(W_C(\alpha_2))\bigr)
\label{app:eq:publiccostinterval}
\end{equation}
therefore gives
\begin{equation}
W_C(\alpha_1)>W_G^*>W_C(\alpha_2)>G_0>0.
\label{app:eq:publicreversal}
\end{equation}
Equations \eqref{eq:publicboundary} and \eqref{eq:boundaryslope} follow by inversion and differentiation of \eqref{eq:publicsolution}.

\emph{A feasible third provider for the public switch.}
The foundation must participate while remaining below both relevant welfare levels. A bound on \(p\) permits a fixed-charter construction with this property. To establish \(p<t<1/5\), combine \eqref{eq:cond1} and \eqref{eq:cond2}:
\[
1+\sqrt{t(2-t)}<\frac dA<2(1-t).
\]
Thus \(\sqrt{t(2-t)}<1-2t\). Since \(t<1/2\), squaring is valid and yields \((1-t)(1-5t)>0\), hence \(t<1/5\).

Choose a foundation with \(\beta=x_P=1/2\) and \(\omega_P=1\). Then \(q_P=3/4\), \(\CP=K\), and
\[
W_P=\ell\left(\frac34-\frac{3p}{2}\right)
+\frac{9\chi}{16}-K.
\]
Consequently,
\begin{equation}
G_0-W_P
=\ell\left(\frac14+\frac p2\right)
+\chi\left((1-p)^2-\frac9{16}\right)>0,
\label{app:eq:foundationbelow}
\end{equation}
because \(p<1/5<1/4\).

For its mission payoffs, choose
\begin{equation}
0<\eta<\frac{\mu-\ell}{\mu+2\delta},\qquad
m_L=0,\qquad m_H=\eta(\mu+2\delta).
\label{app:eq:missionconstruction}
\end{equation}
The implied ranking threshold is \(d_P/\eta=2\delta\). At or above this threshold, the implementer's utility is at most zero; below it, its candidate has strictly positive utility. Its investment is therefore globally optimal. Moreover, eligible mission payoffs are strictly below the alternative's social payoff in both states, and focal mission value is below focal social value.

We next ensure participation without lowering the social cost of philanthropic funds. Set \(H_P(L)=0\). A background portfolio with social value one and mission value \(\lambda_P\) per unit gives \(\omega_P=1\) and
\[
\Phi_P=q_P\eta(\mu+\delta q_P)-\lambda_P(K+L).
\]
Choosing the mission value of the displaced portfolio to satisfy
\begin{equation}
0<\lambda_P<
\min\left\{1,\frac{q_P\eta(\mu+\delta q_P)}{K+L}\right\}.
\label{app:eq:lambdachoice}
\end{equation}
gives strict participation while valuing mission and social displacement on the same portfolio. Combining \eqref{app:eq:foundationbelow} with \eqref{app:eq:publicreversal} proves the public switch with a feasible foundation. Small positive values of \(m_L\) and small admissible perturbations of the other foundation parameters preserve all strict inequalities.

\emph{A switch to philanthropy.}
Here the foundation itself must attain an intermediate welfare value, while government remains below both private values. Use the same \(\alpha_1,\alpha_2\) and select a target \(w\) satisfying
\[
W_C(\alpha_2)<w<W_C(\alpha_1).
\]
For this construction, regard philanthropic welfare as a function \(W_P(\beta,x_P)\) of the charter's accuracy and exclusion probability, holding its social cost at \(K\). At \(\beta=1\), this gives
\begin{equation}
W_P(1,x_P)=G_0+nx_P+\chi p^2x_P^2.
\label{app:eq:philanthropiccurve}
\end{equation}
It increases strictly from \(G_0\) at zero to
\[
B(1,1)-K=W_C(\alpha_0)+\frac{\gamma_C}{2}
\]
at one. Hence it equals \(w\) at the unique interior charter value
\begin{equation}
x_P(w)=
\frac{-n+\sqrt{n^2+4\chi p^2(w-G_0)}}{2\chi p^2}.
\label{app:eq:charterconstruction}
\end{equation}
Keeping this charter fixed, a mission accuracy strictly below but sufficiently close to one preserves
\[
W_C(\alpha_1)>W_P>W_C(\alpha_2)>G_0.
\]
Choose a finite \(\gamma_G>\Gamma(W_C(\alpha_2))\), so that \(G_0<W_G^*<W_C(\alpha_2)\). Private finance is then socially preferred at \(\alpha_1\), and philanthropy at \(\alpha_2\). Conditions \eqref{app:eq:missionconstruction} and \eqref{app:eq:lambdachoice}, using this foundation's \(q_P>0\), again establish its global investment response, strict participation, and mission-payoff bounds. Public financing remains feasible. The charter, mission parameters, and public technology are unchanged between the two alignment levels.

\emph{Equal mission and social portfolio values and bounded private payoffs.}
The preceding constructions work for the given private primitives by selecting a sufficiently small positive \(\lambda_P\). The stronger restriction \(\lambda_P=\omega_P=1\) can also be satisfied on a nonempty subset. Hold \(L,d,\underline r\) and all parameters governing continuation fixed, increase \(\mu\) if necessary, and set \(\bar r=\theta\mu+d\). The private contract, investment, and social welfare are unchanged, while private participation rises. For fixed \(\eta\in(0,1)\), \(m_L\geq0\), and the same threshold \(m_H=\eta(\mu+2\delta)\), philanthropic participation becomes
\begin{equation}
\Phi_P=q_P\eta(\mu+\delta q_P)
-(1-x_P)q_0(\beta)m_L-(K+L),
\label{app:eq:unitmissionparticipation}
\end{equation}
which is strictly positive for sufficiently large \(\mu\). Since \(\theta,\eta<1\), that choice may simultaneously ensure
\[
\theta\mu+d<\mu-\ell,\qquad
\eta(\mu+2\delta)<\mu-\ell.
\]
All private and mission payoffs are then bounded by their corresponding social values. A displaced portfolio with \(m_P(\zeta)=v(\zeta)=1\) for each displaced project \(\zeta\) gives \(\lambda_P=\omega_P=1\); released public resources outside the mission give \(H_P(L)=0\). An asset budget strictly above \(K+L\) completes the construction. Increasing the common payoff level thus secures participation and payoff bounds while leaving the welfare comparison unchanged.

All provider comparisons and participation conditions are strict. Both constructed mission accuracies and charter restrictions can be chosen interior. The global investment bounds and strict commitment curvature provide uniform margins. The conclusions consequently persist under sufficiently small admissible perturbations of the primitives. Appendix~\ref{app:existence} verifies that the displayed analytic conditions and the stronger portfolio and payoff restrictions are simultaneously feasible.
\end{proof}

\subsection{Smooth private commitment costs}\label{app:smooth}

\begin{proof}[Proof of Proposition~\ref{prop:smooth}]
The argument needs a unique private optimum that leaves full protection as \(\alpha\) rises. The relevant object is the investor's marginal value of commitment, denoted \(\mathcal F_C(\alpha,x)\):
\[
\mathcal F_C(\alpha,x)=r(\alpha)\{2Aq(\alpha,x)-d\}-g_C'(x).
\]
Subscripts \(\alpha\) and \(x\) on \(\mathcal F_C\) denote its partial derivatives. The assumed curvature condition gives \(\mathcal F_{C,x}=2Ar^2-g_C''(x)<0\) for every commitment in a neighborhood of \(\alpha_0\). The objective is therefore globally strictly concave. At the transition, \(r=t\), \(x=q=1\), and
\[
\mathcal F_C(\alpha_0,1)=t(2A-d)-g_C'(1)=0.
\]
Strict concavity makes the derivative strictly positive at every smaller commitment. Increasing \(\alpha\) reduces \(\mathcal F_C(\alpha,1)\), so the unique optimum enters the interior; immediately below the transition it is one.

At \((\alpha_0,1)\), the derivatives of the first-order condition are
\[
\mathcal F_{C,\alpha}=-s(2A-d),\qquad
\mathcal F_{C,x}=-\{g_C''(1)-2At^2\}.
\]
Implicit differentiation gives the stated negative commitment derivative. The continuation derivative is \(t x_C^{*\prime}\), and investment is \(\delta\) times continuation. At full commitment the direct welfare effect of \(\alpha\) is zero, while the social derivative with respect to commitment is \(\mathcal S_g>0\). Thus the total welfare derivative is negative. The envelope formula \eqref{eq:participationderivative} remains valid and equals \(s(\bar r-\underline r)>0\) at the transition. Continuity preserves these signs and strict participation on a right interval.

The global investment argument uses only continuation probabilities and ranking thresholds, so Lemma~\ref{lem:investment} applies unchanged. Transition welfare is now \(\ell s+\chi-K-g_C(1)\). Accordingly, if the provider-switch conditions hold with
\[
z=p\{(2-p)\chi-\ell\}-g_C(1),
\]
the public attainable interval and the philanthropic construction used above apply without further changes.
\end{proof}

\subsection{Efficient continuation at a given probability}\label{app:frontier}

\begin{proof}[Proof of Lemma~\ref{lem:frontier}]
Fixing \(q\) holds the implementer's investment and its cost constant. The remaining problem is to locate continuation in the states where it displaces the least valuable alternative. Use \((1-p)u_L+pu_H=q\) to write the allocation term as
\[
\ell\{(1-p)u_L-pu_H\}=\ell(q-2pu_H).
\]
It is maximized by the smallest feasible \(u_H\). When \(q\leq1-p\), the optimum is \(u_H=0\) and \(u_L=q/(1-p)\). When \(q\geq1-p\), it is \(u_L=1\) and \(u_H=[q-(1-p)]/p\). Adding the unchanged investment contribution \(\chi q^2\) gives \eqref{eq:frontier}.

In the second region, increasing the baseline low-state continuation probability to one requires an offsetting reduction of high-state continuation to preserve \(q\). The allocation gain is therefore
\[
2\ell(1-p)(1-u_L)
=2\ell(1-p)(1-\alpha)(1-x),
\]
which proves \eqref{eq:selectivegain}. The public rule has \(u_L=1\) and \(u_H=x\), and thus attains this allocation frontier for its continuation probability.
\end{proof}

\subsection{A nonempty parameter region}\label{app:existence}

The sufficient conditions would have no economic force if their intersection were empty. The following exact parameter values establish a common feasible point for the investment, participation, and provider-switch conditions. Their role is to prove that the required parameter region exists:
\begin{align}
&\rho=\frac15,\quad \nu=1,\quad \theta=\frac12,\quad
p=\frac1{10},\quad \ell=\frac3{10},\quad d=\frac3{20},\notag\\
&\gamma_C=\frac{63}{10000},\quad \mu=2,\quad K=\frac1{10},
\quad L=\frac1{20},\quad \underline r=\frac1{10}.
\label{app:eq:witness}
\end{align}
They imply
\[
\delta=\frac15,\quad A=\frac1{10},\quad \chi=\frac9{50},
\quad D=\frac1{20},\quad t=\frac{63}{500},
\quad \alpha_0=\frac{387}{400}.
\]
In particular,
\[
\frac1{10}<\frac{63}{500}<\frac14=\frac{D}{2A}.
\]
The private global condition follows from
\[
\frac dA=\frac32,
\qquad
t(2-t)=\frac{59031}{250000}<\frac14.
\]
The public global condition follows from \(\ell/\delta=3/2\) and \(p(2-p)=19/100<1/4\). To check the economic requirements, the following values establish a positive social value of retaining protection, strict private participation, and a private welfare level inside the public attainable interval:
\begin{align}
\mathcal S&=\frac{1881}{100000}>0,
&\Pi_0&=\frac{15291}{20000}>0,\notag\\
G_0&=\frac{1579}{5000}>0,
&n&=\frac3{1250}>0,\notag\\
z&=\frac{21}{20000}<\frac n2=\frac3{2500}.
\label{app:eq:witnessconditions}
\end{align}
The initial resource and payoff restrictions also hold strictly:
\[
0<L<\underline r<\theta\mu,
\qquad
\bar r=\frac{23}{20}<\mu-\ell=\frac{17}{10}.
\]

For the feasible foundation in the public-switch construction, set
\[
\eta=\frac12,\quad m_L=\frac1{10},\quad m_H=\frac65,
\quad \beta=x_P=\frac12,
\quad \lambda_P=\omega_P=1,
\quad H_P(L)=0.
\]
Then \(d_P/\eta=2\delta\), \(q_P=3/4\), and \(i_P=3/20\). Investments reaching the mission threshold yield utility at most zero, whereas the candidate yields \(9/800>0\). Full-cost participation and social welfare are
\[
\Phi_P=\frac{101}{160}>0,
\qquad W_P=\frac{29}{160}<G_0.
\]
The high mission payoff \(6/5\) is strictly below the low social payoff \(17/10\). For the philanthropic switch, the same mission-payoff and portfolio parameters work with the charter in \eqref{app:eq:charterconstruction} and \(\beta\) sufficiently close to one. At \(\beta=1\), \(q_P\geq9/10\), so \eqref{app:eq:unitmissionparticipation} is bounded below by
\[
\frac9{10}\eta\mu-m_L-(K+L)=\frac{13}{20}>0.
\]
Strict participation persists when \(\beta\) is reduced slightly. Thus both switches, all participation requirements, and the additional payoff bounds coexist with unit mission and social values of the displaced portfolio. Since all inequalities used in the constructions are strict, the witness belongs to a nonempty admissible neighborhood with the same properties, holding this unit-value normalization fixed.

\end{document}